\documentclass[reprint,aps,prl,amsmath,amssymb,superscriptaddress,floatfix,footinbib]{revtex4-2}

\usepackage{graphicx}
\usepackage{xcolor}
\usepackage{hyperref}
\usepackage{amssymb, amsfonts}
\usepackage{slashed}
\usepackage[compat=1.1.0]{tikz-feynman}
\usepackage[compat=1.1.0]{tikz-feynhand}
\usepackage{simpler-wick}
\usepackage{bm}
\usepackage{mathtools}

\newcounter{diag}
\newcommand{\namediag}[1]{\refstepcounter{diag} \thediag \label{#1}}
\renewcommand{\thediag}{\Alph{diag}}

\newcommand{\bbm}[1]{\bar{\bm{#1}}}
\newcommand{\et}{\bm{\varepsilon}}
\newcommand{\Tr}{{\rm Tr}}

\newcommand{\ismail}[2]{\if\relax\detokenize{#2}\relax\else\marginpar{\raggedright\footnotesize\textcolor{red}{Ismail: #2}}\fi\textcolor{red}{\textbf{#1}}}

\definecolor{CBlue}{RGB}{0,76,153}

\newcommand{\kap}{\kappa}

\definecolor{lcolor}{rgb}{0.5,0,0}
\definecolor{citcolor}{rgb}{0,0.3,0.0}
\hypersetup{breaklinks=true,colorlinks=true,citecolor=citcolor,urlcolor=blue,linkcolor=lcolor}

\begin{document}

\title{Modification of virtual quark splitting in the Glasma}
\author{Tuomas Lappi}
\affiliation{University of Jyv\"askyl\"a, Department of Physics,
    P.O. Box 35, FI-40014 University of Jyv\"askyl\"a, Finland.}
\affiliation{Helsinki Institute of Physics, P.O. Box 64, FI-00014 University of Helsinki, Finland}
\author{Ismail Soudi}
\email[Corresponding author: ]{isma@physik.uni-bielefeld.de}
\affiliation{Faculty of Physics, Bielefeld University, Bielefeld D-33615, Germany}
\date{\today}

\begin{abstract}
    We study how the vacuum emission of a virtual high energy parton is modified by the interaction with a dense, short-lived gluon field. Using methods borrowed from small-$x$ physics allows us to include both vacuum showering and medium modification at the amplitude level, and cleanly extract the effect of virtuality on the medium-induced rate. The virtual quark is constructed by absorbing a high energy photon, and we develop a model to localize this hard scattering in light cone time with a Gaussian wave packet. The framework could be applied to both the early stages of heavy-ion collisions and to high energy proton-nucleus collisions.
\end{abstract}
\maketitle

\paragraph{Introduction}

Heavy-ion collisions create quark-gluon plasma (QGP) through an early stage of highly occupied gluon fields, which subsequently approach local equilibrium and finally hadronize into the particles observed at the detector \cite{McLerran:1993ni, McLerran:1993ka, Kovner:1995ja, Lappi:2006fp, Gelis:2010nm, Schlichting:2019abc}.
High-energy particles and jets are produced at the earliest times and can therefore probe this whole evolution \cite{Cunqueiro:2021wls, Apolinario:2022vzg, Andres:2019eus, Cao:2024pxc}.

Most studies of medium modifications of jets focus on the quark-gluon plasma (QGP) phase. In such an equilibrium medium, repeated soft scatterings of a high-energy parton lead to induced radiation.
This is the physics described by BDMPS-Z, AMY, higher-twist approaches, and related formalisms \cite{Baier:1996kr, Baier:1996sk, Zakharov:1996fv, Arnold:2002ja, Arnold:2002zm, Arnold:2008iy, Wang:2001ifa, Cao:2024pxc} (cf.~\cite{Armesto:2011ht} for a comparison), where typically one treats the length of the medium as parametrically large.
However, the densest matter that the jets must traverse occurs in the pre-equilibrium stage  before the formation of the plasma. The thermalization stage can be addressed using kinetic theory~\cite{Boguslavski:2024ezg,Barata:2025agq} and the earliest glasma stage using classical gluon fields~\cite{Ipp:2020mjc, Ipp:2020nfu, Carrington:2021dvw, Carrington:2022bnv, Avramescu:2023qvv,Avramescu:2026qro}. The picture emerging from these  calculations points to the interaction of the jet with the glasma as a single sizable transverse momentum kick to the jet, on time scales of the order of the inverse saturation scale, rather than a succession of independent scatterings during a longer time interval. Such  a single large momentum transfer from a background field is similar to a single scattering in GLV or in the opacity expansion \cite{Gyulassy:1999zd, Wiedemann:2000za, Gyulassy:2003mc}.

Whether the early momentum broadening also produces radiation and contributes to jet energy loss has recently been studied for energetic partons in glasma backgrounds \cite{Barata:2024xwy}.
This study, however, treats the probe as an energetic on-shell parton.
At such early times, a high-energy parton produced in the hard process is not expected to be an on-shell asymptotic state when it crosses the field; it may still be virtual, with its vacuum shower developing.
Related questions have been studied in nuclear DIS and in medium-modified shower evolution, where a highly virtual parton radiates while propagating through nuclear matter or an extended QCD medium \cite{Guo:2000nz, Wang:2001ifa, Majumder:2009ge}. The interplay between jet virtuality and medium interactions in hot QCD matter was very recently discussed in Ref.~\cite{Lamas:2026ntq} as an extension of the BDMPS-Z formalism.
The interplay between jet showering and  strong color fields could also allow jets to probe saturation effects in nuclear gluon fields at  the future Electron-Ion Collider (EIC), in analogy with how jet quenching probes the QGP in heavy-ion collisions \cite{Accardi:2012qut, AbdulKhalek:2021gbh}.

Modeling interactions of jets with QCD matter typically separates medium-induced and vacuum emissions at the cross section level. To understand jet evolution at the earliest stage  one needs a physically explicit framework to simultaneously describe a vacuum-like emission from a virtual parton, and the interaction of the system with a very short-lived but strong color field. To  quantify the validity of a probabilistic approach one needs a description that reduces to the two limits at the amplitude level. It is the purpose of this letter to provide such a framework.

In this letter we compute how a dense gluon field modifies the vacuum splitting of a virtual parton, keeping the finite virtuality scale of the parton explicit.
A convenient language for this is provided by the QCD ``shockwave''~\cite{Balitsky:2004rr,Balitsky:2005we,Gimeno-Estivill:2026wif} picture, which appears as the high-energy, or equivalently short medium, limit of the jet-medium interaction \cite{Li:2023jeh}.
The shockwave picture allows for an effective calculation of what are essentially $2\to2, 3\to 2$ and $4\to 2$ processes, which include both the collision of two particles to produce a virtual particle in a physically tractable way, followed by its further interactions with the medium.
Our amplitude  describes both the vacuum splitting and medium modifications, and allows a quantification of their relative effects and interference consistently within the same calculation, in terms of the physical scales of the problem.

\begin{figure*}[t]
    \hfill
    \includegraphics[width=0.25\textwidth]{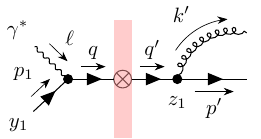}
    \hfill
    \includegraphics[width=0.25\textwidth]{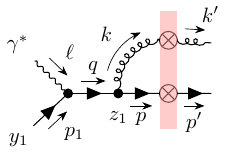}
    \hfill
    \includegraphics[width=0.25\textwidth]{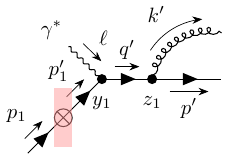}
    \hfill\rule{0pt}{1pt}
    \\
    \hfill    \namediag{fig:A} \rule{7em}{0pt} \hfill \namediag{fig:B} \hfill \rule{7em}{0pt} \namediag{fig:C} \hfill\rule{0pt}{1pt}
    \caption{Shockwave insertions for the three time-orderings.}
    \label{fig:Diagrams}
\end{figure*}

\paragraph{The amplitude}%
We construct the virtual off-shell jet in a DIS-like setup, by starting with an on-shell high-energy quark with momentum $p_1$, which is struck by a spacelike virtual photon carrying momentum $\ell$ (with virtuality $2\ell^+\ell^- = -Q^2$). After absorbing the photon, the quark is timelike off-shell, and  subsequently splits into a quark with momentum $p'$ and a gluon with momentum~$k'$.  To study medium modifications to this vacuum-like process, we make the  scattering process occur in the  background of a colored shockwave. Three  distinct time-orderings need to be taken into account, as depicted in Fig.~\ref{fig:Diagrams}: diagrams~\ref{fig:A} and \ref{fig:B} represent interactions with the quark before or after the splitting, respectively, whereas diagram~\ref{fig:C} depicts the interaction with the quark before the photon vertex.

We take the momentum $p_1$ to be along the $-z$ direction, so that all the plus momentum of the virtual quark is inherited from the photon, $q^+=\ell^+$. Working in the light cone gauge $A^+ = 0$, both for the shockwave field and the emitted gluon, this choice has two effects. Firstly, gluon emissions from before the photon vertex do not contribute to the final-state vacuum shower, and we can neglect them here. We leave a study of initial-state radiation which could be included with such $u$-channel diagrams to future work. Secondly, because the large plus momentum in the initial $\gamma^*+q$ state is carried only by the colorless photon, the eikonal Wilson line operator from the shockwave in diagram~\ref{fig:C} reduces to an identity matrix. It nevertheless has to be included to get the correct vacuum amplitude.

The background gluon fields are  localized as a shockwave at~$x^+ = 0$.
The eikonal interaction with partons is described by Wilson lines in the fundamental ($\mathcal{U}_F$) and adjoint ($\mathcal{U}_A$) representations.
We denote the momentum fractions of the emitted gluon by $y = k'^+\!/\ell^+$ and the final state quark by $1-y = p'^+\!/\ell^+$.
In vacuum, the kinematics of the splitting dictate that the invariant mass of the intermediate quark prior to splitting satisfies~$M^2 \equiv (\ell + p_1)^2 = \frac{\bm{k}'^2}{y(1-y)}$.
We obtain the amplitude for the process as
\begin{align}
    \mathcal{A}_A
    = & -g\mathcal{N}_0 \int d^2\bm{b} \int d^2\bm{r}~
    e^{-i\bm{b}\cdot\bm{p}' - i\bm{r}\cdot\bm{k}'}
    \nonumber\\
      & \times \phi^{\lambda,s}_0(\bm{r}-\bm{b})
    t^a\mathcal{U}_F(\bm{b}+y(\bm{r}-\bm{b}))
    \;,\label{eq:Aa}\\
    \mathcal{A}_B
    = & g\mathcal{N}_0 \int d^2\bm{b}\int d^2\bm{r}~
    e^{-i\bm{b}\cdot\bm{p}' - i\bm{r}\cdot\bm{k}'}
    \nonumber\\
      & \times \phi^{\lambda,s}_+(\bm{r}-\bm{b})
    \mathcal{U}_F(\bm{b})t^b
    \mathcal{U}_A(\bm{r})^{ab}
    \;,\label{eq:Ab}\\
    \mathcal{A}_C
    = & g\mathcal{N}_0 \int d^2\bm{b}\int d^2\bm{r}~
    e^{-i\bm{b}\cdot\bm{p}' - i\bm{r}\cdot\bm{k}'}
    \nonumber\\
      & \times \left[
        \phi^{\lambda,s}_0(\bm{r}-\bm{b})
        -\phi^{\lambda,s}_-(\bm{r}-\bm{b})
        \right]
    t^a\;.\label{eq:Ac}
\end{align}
where $\mathcal{N}_0 = 2e_q\frac{\sqrt{p_1^- \ell^+}}{p_1^- + \ell^-}$ is the photon vertex factor.
This amplitude generalizes the result of  Ref.~\cite{Marquet:2007vb} for gluon emission from a quark interacting with a target color field to the case of timelike virtuality.

The light cone wave functions in this expression  are defined as:
\begin{eqnarray}
    \label{eq:phi0}
    \phi^{\lambda,s}_0(\bm{r})
    =& \frac{i\sqrt{1-y}\left[\delta^{\lambda,s}+(1-y)\delta^{\lambda,-s}\right]\bm{r}\cdot\et_\lambda^*}{\pi\bm{r}^2}
    \;,&\\
    \label{eq:phipm}
    \phi^{\lambda,s}_\pm(\bm{r})
    = & \mp i\kap|\bm{r}|  K_1(\mp i\kap |\bm{r}|)
    \phi^{\lambda,s}_0(\bm{r})
    \;. \quad &
\end{eqnarray}
Here $\phi^{\lambda,s}_0(\bm{r})$ is the standard transverse Weizsäcker-Williams wave function for collinear gluon emission.
The wave functions $\phi^{\lambda,s}_\pm(\bm{r})$ depend on the effective transverse momentum scale~$\kap^2=y(1-y)M^2$.
The modified Bessel functions $K_1(\mp i \kap |\bm{r}|)$, equivalently Hankel functions $H_1^{(1,2)}$, result from the poles in the momentum space wave function at the point where light cone energy $k^-$ is conserved in the emission process.
The signs reflect the $i\varepsilon$ prescriptions in the LCPT energy denominators (see Ref.~\cite{Beuf:2024msh}).
To physically interpret the signs, note that states evolve in light-cone time as $e^{-iHx^+}$, so that a vertex at $x^+$ carries the phase $e^{i(E_{\rm out}-E_{\rm in})x^+}$.
A splitting before the shockwave belongs to the incoming state, with energy denominators $1/(E_{\rm out}-E_{\rm in}-i\varepsilon)$, which makes the $x^+$ integral converge at $x^+\to -\infty$. Physically the  $\phi_+\sim e^{i\kap|\bm r|}$ at large $|\bm r|$ in $\mathcal{A}_B$ is an outgoing scattered wave in a quantum mechanical scattering problem. A splitting after the shockwave has an outgoing state  wavefunction with $+i\varepsilon$, which gives the $\phi_-$ in $\mathcal{A}_C$. Writing $\mathcal{A}_C$ as a difference of two wavefunctions, achieved by a partial fraction decomposition of the energy denominators, makes it easier to combine with the other amplitudes.

\paragraph{Vacuum and medium contributions}

The purely medium-induced amplitude is obtained by taking the virtual quark to be on shell, with $M\to0$. In this limit the Bessel function~$\mp i\kap|\bm r| K_1(\mp i\kap|\bm r|) \to 1$, restoring~$\phi^{\lambda,s}_\pm(\bm{r}) \to \phi^{\lambda,s}_0(\bm{r})$. In the medium-induced contribution the amplitude $\mathcal{A}_C$ vanishes, and $\mathcal{A}_A$ and $\mathcal{A}_B$ reduce to the result of Ref.~\cite{Marquet:2007vb}. If one then takes the vacuum limit $\mathcal{U}_F = \mathcal{U}_A = \bm{1}$, the coordinate integrals can be performed, yielding delta functions in momentum that allow $\mathcal{A}_A$ and $\mathcal{A}_B$ to cancel.

Let us then take  the vacuum limit ($\mathcal{U}_F = \mathcal{U}_A = \bm{1}$) keeping the virtuality $M > 0$.
Now we can combine the wave functions and integrate over one of the transverse coordinates, which yields
\begin{multline} \label{eq:vacuum}
    \mathcal{A}_0
    = g\mathcal{N}_0
    (2 \pi)^2 \delta^{(2)}(\bm{p}'  +\bm{k}')
    \\ \times
    \int d^2\bm{v}~
    e^{-i\bm{v}\cdot\bm{k}'}
    t^a
    \left[\phi^{\lambda,s}_+(\bm{v}) - \phi^{\lambda,s}_-(\bm{v})\right]\;,
\end{multline}
Since there is no shockwave, transverse momentum is conserved at the amplitude level, $\bm{p}' = -\bm{k}'$. The plus-momentum conservation delta function has been stripped away in the definition of the eikonal scattering amplitude in terms of the matrix element~\cite{Bjorken:1970ah}.

In momentum space, the wave functions $\phi_\pm$ take the form
\begin{align}
    \phi_\pm(\bm{k}') \propto \frac{1}{\bm{k}'^2 - \kap^2 \mp i\varepsilon}\;,
\end{align}
making it evident that Eq.~(\ref{eq:vacuum}) provides a Sokhotski–Plemelj representation of the vacuum delta function, i.e.~$\phi_+(\bm{k}') - \phi_-(\bm{k}') \propto \delta(\bm{k}'^2 - \kap^2)$. This is typical of light cone perturbation theory: the vertices conserve 3-momentum, but energy conservation is only recovered from the poles of the energy denominators.

To separate the vacuum and medium contributions, it is convenient to express all the wave functions in terms of $\phi^{\lambda,s}_0$.
The wave functions $\phi^{\lambda,s}_\pm$ differ from $\phi^{\lambda,s}_0$ only by a Bessel function factor, and since $K_1(z^*)={[K_1(z)]}^*$, these two factors are complex conjugates of each other.
We can write $\phi^{\lambda,s}_+=[1+\Delta]\phi^{\lambda,s}_0$ and $\phi^{\lambda,s}_-=[1+\Delta^*]\phi^{\lambda,s}_0$, with $\Delta$ defined below.
We separate the amplitude into physically distinct contributions $\mathcal{A} = \mathcal{A}_{\rm VL} + \mathcal{A}_{\rm MI}$, with
\begin{eqnarray}
    &\mathcal{A}_{\rm MI}
    = g\mathcal{N}_0 \int d^2\bm{b} d^2\bm{r}~
    e^{-i\bm{b}\cdot\bm{p}'-i\bm{r}\cdot\bm{k}'}
    \phi^{\lambda,s}_0(\bm{r}-\bm{b})&
     \\
    & \times
    \Big\{
    \mathcal{U}_F(\bm{b})t^b \mathcal{U}_A(\bm{r})^{ab} -  t^a\mathcal{U}_F(\bm{b}+y(\bm{r}-\bm{b}))
    \Big\}\;,&
    \nonumber \\
    &\mathcal{A}_{\rm VL}
    = g\mathcal{N}_0 \int d^2\bm{b} d^2\bm{r}~
    e^{-i\bm{b}\cdot\bm{p}'-i\bm{r}\cdot\bm{k}'}
    \phi^{\lambda,s}_0(\bm{r}-\bm{b})&
     \\
    & \times
    \Big\{
    \Delta(\kap|\bm{r}-\bm{b}|)\,
    \mathcal{U}_F(\bm{b})t^b \mathcal{U}_A(\bm{r})^{ab}
    -{\left[\Delta(\kap|\bm{r}-\bm{b}|)\right]}^* t^a
    \Big\}\;,&
    \nonumber
    \label{eq:Asources}
\end{eqnarray}
where we introduced the shorthand
\begin{align}
    \Delta(\kap|\bm r-\bm b|)
    \equiv & -i\kap|\bm r-\bm b|K_1(-i\kap|\bm r-\bm b|)-1
    \nonumber\\
    =      & \frac{i\pi \kap|\bm r-\bm b|}{2}
    H_1^{(1)}(\kap|\bm r-\bm b|)-1\;.
\end{align}
Its limiting forms are
\begin{align}
     & \Delta(\kap|\bm r-\bm b|)
    \simeq
    \nonumber\\
     &
    \begin{cases}
        -\frac{\kap^2|\bm r-\bm b|^2}{2}
        \left[\ln\frac{e^{\gamma_E-\frac12}\kap|\bm r-\bm b|}{2}
            -\frac{i\pi}{2}\right]
        , & \kap|\bm{r} - \bm{b}| \ll 1 \\
        \sqrt{\frac{\pi \kap|\bm r-\bm b|}{2}}\,
        e^{i(\kap|\bm r-\bm b|-\pi/4)}-1
        , & \kap|\bm{r} - \bm{b}| \gg 1 \\
    \end{cases}
\end{align}
The first contribution $\mathcal A_{\rm MI}$, is the difference between the quark--gluon pair and its parent quark crossing the shockwave.
It is precisely the purely medium-induced amplitude of Ref.~\cite{Marquet:2007vb}, which does not depend on the virtual mass $M$ and vanishes both in vacuum, $\mathcal U=\bm 1$, and when the shockwave cannot resolve the pair, in which case the pair is color rotated like its parent quark.
The second contribution $\mathcal A_{\rm VL}$, is the vacuum-like emission from the photon vertex, and it vanishes in the on-shell limit as $\Delta \to 0$.
The term with $\Delta$ corresponds to a splitting before the shockwave, with the outgoing scattered wave $e^{i\kap|\bm r-\bm b|}$, after which the quark--gluon pair interacts with the shockwave.
The term with complex conjugate $\Delta^*$ is the splitting after the shockwave, which is not affected by the medium and is exactly the amplitude $\mathcal A_C$.
In the vacuum limit $\mathcal A_{\rm MI}$ vanishes, and the two terms of $\mathcal A_{\rm VL}$ combine into the standing wave $\Delta-\Delta^*=i\pi\kap|\bm r-\bm b|J_1(\kap|\bm r-\bm b|)$, recovering the vacuum amplitude $\mathcal A_0$ of Eq.~\eqref{eq:vacuum}.

\paragraph{Gluon emission rate}

The gluon radiation is written using the medium average of the squared amplitude as
\begin{align}
    \frac{d\Gamma(\ell^+, M^2)}{dy d^2 \bm{k}'}
    = {} & \frac{1}{16\pi^3\ell^+S_\perp T}\,\frac{\ell^+}{2p_1^- \ell^+}
    \nonumber\\
         & \times \int \frac{d^2\bm{p}'}{(2\pi)^2} \frac{\sum_{\lambda,s} \langle |\mathcal{A}|^2 \rangle }{8y(1-y)\ell^+N_c}
    \;, \label{eq:RateEq}
\end{align}
where $\frac{1}{2p_1^- \ell^+}$ is the flux factor, $\frac{1}{2N_c}$ averages over initial-quark spins and colors, and $\frac{1}{4y(1-y)\ell^+}$ stems from the final-state phase space.
The factor $1/(16\pi^3\ell^+S_\perp T)$ compensates the normalization of the plane-wave  states which result in $\delta$-functions of the transverse momentum, $(2\pi)^2\delta^{2}(\bm{0})=S_\perp$ with $S_\perp$ the transverse area, and of the light-cone energy, $2\pi\delta(0)=T$ with $T$ the total light-cone time, so that $d\Gamma$ is a rate per unit light-cone time.

Splitting the amplitude into vacuum  and medium parts, the vacuum contribution to the rate is
\begin{align}
    \frac{d\Gamma_{\rm vac}(y, M^2)}{dy d(k'^2)}
    = & 2\pi e_q^2 \frac{\alpha_s}{2\pi}
    \left[\frac{y(1-y)k'^2}{\kap^4} \delta(k'^2 - \kap^2) \right]
    \nonumber\\
      & \times P_{gq}(y)\;,
\end{align}
where $P_{gq}(y) = C_F\frac{1 + (1-y)^2}{y}$ is the DGLAP splitting function for~$q \to qg$.
The term between brackets can be simplified greatly by replacing~$k'^2 \to \kap^2$, but we keep it in this form to compare with the medium-modified result.

\begin{widetext}
    Squaring Eq.~\eqref{eq:Asources} and averaging over the target, the spin sum of $\phi^{\lambda,s}_0$ factors out, and the averaged squared amplitude separates into three contributions, $\langle|\mathcal A|^2\rangle=\langle|\mathcal A_{\rm VL}|^2\rangle+\langle|\mathcal A_{\rm MI}|^2\rangle+2\mathrm{Re}\langle\mathcal A_{\rm VL}\mathcal A_{\rm MI}^\dagger\rangle$.
    The vacuum-like emission gives
    \begin{align}
        \left\langle |\mathcal{A}_{\rm VL}|^2 \right\rangle
        = & g^2\mathcal{N}_0^2 C_F N_c \int d^2\bm{b} d^2\bm{r} d^2\bar{\bm{b}} d^2\bar{\bm{r}}~
        e^{-i(\bm{b}-\bar{\bm{b}})\cdot\bm{p}' - i(\bm{r}-\bar{\bm{r}})\cdot\bm{k}'} \sum_{\lambda, s}
        \phi^{\lambda,s}_0 {\left[\phi^{\lambda,s}_0\right]}^*
        \nonumber\\
          & \times \Bigg\{
        \Delta(\kap|\bm{r}-\bm{b}|) {\left[\Delta(\kap|\bbm{r}-\bbm{b}|)\right]}^*
        S^{(4)}(\bm{b},\bm{r},\bar{\bm{b}},\bar{\bm{r}})
        +{\left[\Delta(\kap|\bm{r}-\bm{b}|)\right]}^* \Delta(\kap|\bbm{r}-\bbm{b}|)
        \nonumber\\
          & \qquad
        -2\mathrm{Re}\left[\Delta(\kap|\bm{r}-\bm{b}|)\Delta(\kap|\bbm{r}-\bbm{b}|)\,\tilde{S}^{(2)}(\bm{b},\bm{r})\right]
        \Bigg\}\;.
        \label{eq:AVL_squared}
    \end{align}
    The first term describes a splitting before the shockwave, followed by the broadening of both the quark and the gluon, and the second term is the splitting after the shockwave.
    The third term is the interference between these two time orderings of the photon vertex.
    In the vacuum limit all the averages are equal to unity and Eq.~\eqref{eq:AVL_squared} reduces to the vacuum result, $\langle|\mathcal A_{\rm VL}|^2\rangle=|\mathcal A_0|^2$, while in the on-shell limit it vanishes.
    The medium-induced contribution is
    \begin{align}
        \left\langle |\mathcal{A}_{\rm MI}|^2 \right\rangle
        = & g^2\mathcal{N}_0^2 C_F N_c \int d^2\bm{b} d^2\bm{r} d^2\bar{\bm{b}} d^2\bar{\bm{r}}~
        e^{-i(\bm{b}-\bar{\bm{b}})\cdot\bm{p}' - i(\bm{r}-\bar{\bm{r}})\cdot\bm{k}'} \sum_{\lambda, s}
        \phi^{\lambda,s}_0 {\left[\phi^{\lambda,s}_0\right]}^*
        \nonumber\\
          & \times \Bigg\{
        S^{(4)}(\bm{b},\bm{r},\bar{\bm{b}},\bar{\bm{r}})
        - S^{(3)}(\bm{b},\bm{r}, \bar{\bm{b}}+y(\bar{\bm{r}}-\bar{\bm{b}}))
        - {\left[S^{(3)}(\bar{\bm{b}}, \bar{\bm{r}}, \bm{b}+y(\bm{r}-\bm{b}))\right]}^*
        \nonumber\\
          & \qquad
        + S^{(2)}(\bm{b}+y(\bm{r}-\bm{b}), \bar{\bm{b}}+y(\bar{\bm{r}}-\bar{\bm{b}}))
        \Bigg\}\;.
        \label{eq:AMI_squared}
    \end{align}
    This is the same as obtained in the on-shell limit ($M^2\to0$) in Ref.~\cite{Marquet:2007vb}.
    Finally, the interference between the vacuum-like and the medium-induced emissions can be expressed as
    \begin{align}
        2\mathrm{Re}\left\langle \mathcal{A}_{\rm VL} \mathcal{A}_{\rm MI}^\dagger \right\rangle
        = & 2\mathrm{Re} \bigg\{ g^2 \mathcal{N}_0^2 C_F N_c
        \int d^2\bm{b} d^2\bm{r} d^2\bar{\bm{b}} d^2\bar{\bm{r}}~
        e^{-i(\bm{b}-\bar{\bm{b}})\cdot\bm{p}' - i(\bm{r}-\bar{\bm{r}})\cdot\bm{k}'}
        \sum_{\lambda, s}
        \phi^{\lambda,s}_0 {\left[\phi^{\lambda,s}_0\right]}^*
        \nonumber\\
          & \times \Bigg\{
        \Delta(\kap|\bm{r}-\bm{b}|)
        \left[ S^{(4)}(\bm{b},\bm{r},\bar{\bm{b}},\bar{\bm{r}})
            - S^{(3)}(\bm{b},\bm{r}, \bar{\bm{b}}+y(\bar{\bm{r}}-\bar{\bm{b}}))\right]
        \nonumber\\
          & \qquad
        -{\left[\Delta(\kap|\bm{r}-\bm{b}|)\right]}^*
        \left[ {\left[\tilde{S}^{(2)}(\bar{\bm{b}},\bar{\bm{r}})\right]}^* - {\left[\tilde{S}^{(1)}(\bar{\bm{b}}+y(\bar{\bm{r}}-\bar{\bm{b}}))\right]}^*\right]
        \Bigg\}\bigg\}\;.
        \label{eq:interf_sources}
    \end{align}
    This contribution is new and results from the virtuality; it vanishes both in the vacuum and in the on-shell limit.
    The first term is the interference of the medium-induced emission with a splitting before the shockwave, and the second with the splitting after the shockwave.
    In this form the vacuum-like, the medium-induced and the interference contributions are thus identified term by term.
\end{widetext}
For compactness, the wave function arguments are suppressed in Eqs.~\eqref{eq:AVL_squared}--\eqref{eq:interf_sources}.
In Eq.~\eqref{eq:AVL_squared} the real part is taken together with the exchange of barred and unbarred coordinates.

In the equations above, we employed the usual multipole definitions as in the literature
\begin{align}
    S^{(2)}(\bm{b},\bbm{b})
     & = \frac{1}{N_c} \left\langle \Tr \left[\mathcal{U}_F(\bm{b}) \mathcal{U}_F^\dagger(\bbm{b}) \right] \right\rangle,\\
    S^{(3)}(\bm{b},\bm{r},\bbm{b})
     & = \frac{1}{C_F N_c} \left\langle \Tr
    \left[\mathcal{U}_F^\dagger(\bbm{b}) t^a\mathcal{U}_F(\bm{b}) t^b \right]
    \mathcal{U}_A^{ab}(\bm{r})  \right\rangle,\\
    S^{(4)}(\bm{b},\bm{r},\bbm{b},\bbm{r})
     & = \frac{1}{C_F N_c}
    \nonumber\\
     &
    \left\langle \Tr
    \left[t^b\mathcal{U}_F^\dagger(\bbm{b}) \mathcal{U}_F(\bm{b}) t^a\right]
    \mathcal{U}_A^{ca}(\bm{r}) \mathcal{U}_A^{cb}(\bbm{r}) \right\rangle,
\end{align}
with $\mathcal{U}_A^{ab}=2\Tr [t^a\mathcal{U}_F t^b\mathcal{U}_F^\dagger]$, normalized such that $S^{(n)}=1$ when all coordinates coincide.
For terms with interference between Wilson lines and vacuum identities, we introduce new notation for the multipoles
\begin{align}
    \tilde{S}^{(1)}(\bm{b})
    = & \frac{1}{N_c} \left\langle \Tr [\mathcal{U}_F(\bm{b})] \right\rangle\;,\\
    \tilde{S}^{(2)}(\bm{b},\bm{r})
    = & \frac{1}{C_F N_c} \left\langle \Tr \left[t^a \mathcal{U}_F(\bm{b}) t^b\right] \mathcal{U}^{ab}_A(\bm{r}) \right\rangle\;.
\end{align}
We retain these target averages in their unevaluated form.
Gaussian averages of one and general products of Wilson lines are worked out explicitly in Ref.~\cite{Fukushima:2007dy}.
Repeatedly using the Fierz identity and large-$N_c$ factorization, we can write $\tilde{S}^{(2)}(\bm{b},\bm{r})$ in terms of the dipole and the monopole
\begin{align}
    \tilde{S}^{(2)}(\bm{b},\bm{r})
     & \simeq \frac{1}{2C_F N_c} \left[
        N_c^2 S^{(2)}(\bm{b},\bm{r}) \tilde{S}^{(1)}(\bm{r})-\tilde{S}^{(1)}(\bm{b})\right]\;.
\end{align}
For a Gaussian target the averages are known exactly at finite $N_c$~\cite{Fukushima:2007dy}, e.g.\ $\tilde{S}^{(2)}(\bm{b},\bm{r}) = \tilde{S}^{(1)}(\bm{b})\,{[S^{(2)}(\bm{b},\bm{r})]}^{N_c/2C_F}$, which reduces to the expression above at large $N_c$.
The multipoles $\tilde{S}^{(1)}$ and $\tilde{S}^{(2)}$ are not color singlet operators, and their expectation values should vanish when averaging over a large color neutral target~\cite{Fukushima:2007dy}.
In this limit the splitting after the shockwave no longer interferes with the medium-induced emission, since the color rotation of the quark by the target distinguishes the two.
The medium-induced emission still interferes with the splitting before the shockwave, through the color singlet combination $S^{(4)}-S^{(3)}$ in Eq.~\eqref{eq:interf_sources}.
It is remarkable that although the interference vanishes both without a shockwave field and for an on-shell quark, it contributes in the case of a dense color field following a gauge invariant color neutral distribution.
This exposes an interesting angle into whether the vacuum and medium-induced emissions can be separately treated probabilistically, a question that is potentially also related to the initial state emissions that we have neglected here.

\paragraph{Localizing the photon vertex}

All the diagrams \ref{fig:A}, \ref{fig:B} and \ref{fig:C} are needed to recover the correct vacuum emission rate, because we treated the incoming particles as completely delocalized plane waves and thus the vacuum emission rate is independent of light cone time. However, the contribution \ref{fig:C} where the photon vertex is after the shockwave might seem somewhat unnatural for the physical situation of jet quenching in a heavy ion collision. We can address this by modifying our formalism and
weighting the photon vertex at light-cone time $x^+$ with the envelope
\begin{align}
    g(x^+-x_0^+)=e^{-(x^+-x_0^+)^2/2\sigma^2}\;.
\end{align}
Here $x_0^+$ is the position of the hard vertex relative to the shockwave at $x^+=0$, and $\sigma$ is its duration.
The relevant timescale to which these should be compared is given by the formation time of the vacuum emission
\begin{align}
    \tau_f = \frac{1}{p_1^-+\ell^-} = \frac{2\ell^+}{M^2}\;.
\end{align}
The separation between contributions \ref{fig:A}, \ref{fig:B} on one hand and \ref{fig:C} on the other hand is based on whether light cone time integral runs before or after the shockwave, expressed in terms of the integrals
\begin{align}
    G_{\rm before}(\omega) & = -\frac{i}{\tau_f}\int_{-\infty}^{0} dx^+\, e^{-(x^+-x_0^+)^2/2\sigma^2}\, e^{i\omega x^+}\;,
    \nonumber\\
    G_{\rm after}(\omega)  & = -\frac{i}{\tau_f}\int_{0}^{\infty} dx^+\, e^{-(x^+-x_0^+)^2/2\sigma^2}\, e^{i\omega x^+}\;.
    \label{eq:defG}
\end{align}
The localized vertex replaces $-\phi_0$, $\phi_+$ and $\phi_0-\phi_-$ in Eqs.~(\ref{eq:Aa})--(\ref{eq:Ac}) by
\begin{align}
    \phi^{\lambda,s}_A(\bm{k}) & = -G_{\rm before}(-1/\tau_f)\,\phi^{\lambda,s}_0(\bm{k})\;,
    \nonumber\\
    \phi^{\lambda,s}_B(\bm{k}) & = \big[G_{\rm before}(-1/\tau_f)-G_{\rm before}(\omega_{\bm{k}})\big]\,\phi^{\lambda,s}_0(\bm{k})\;,
    \nonumber\\
    \phi^{\lambda,s}_C(\bm{k}) & = -G_{\rm after}(\omega_{\bm{k}})\,\phi^{\lambda,s}_0(\bm{k})\;,
    \label{eq:phiX}
\end{align}
written in momentum space, with $\bm{k}$ the relative transverse momentum of the pair at the emission.
These wave functions are derived in the Supplemental Material.
Here  $-1/\tau_f$ results from the light cone energy difference between the on-shell energy of the bare parent quark at the shockwave and the final state quark-gluon system, which localizes the gluon emission to happen within the formation time $\tau_f$.
The (small $\sim 1/\sigma$) difference of the energy of the state and the on-shell energy of the final quark-gluon system
\begin{align}
    \omega_{\bm{k}}=\frac{\bm{k}^2-\kap^2}{\kap^2\tau_f}\;.
\end{align}
results from the fact that the localization of the photon vertex in time violates energy conservation.
From Eq.~\eqref{eq:defG} we clearly see that by choosing $x_0^+ \ll -\sigma$ we can eliminate the contribution of diagram \ref{fig:C}.
Without the shockwave the three orderings add up to
\begin{align}
    \phi_A+\phi_B+\phi_C
     & =-G(\omega_{\bm{k}})\,\phi_0(\bm{k})\;,
    \nonumber\\
    G=G_{\rm before}+G_{\rm after}
     & =-\frac{i}{\tau_f}\sqrt{2\pi}\,\sigma\,e^{i\omega x_0^+-\omega^2\sigma^2/2}\;.
\end{align}
The vacuum spectrum is therefore proportional to $e^{-\omega_{\bm{k}}^2\sigma^2}$, a peak around $\bm{k}^2=\kap^2$ of width $\kap^2\tau_f/\sigma$, which in the limit $\sigma\to \infty$ recovers the $\delta(\bm{k}^2-\kap^2)$ of the plane wave. We propose to pursue this Gaussian regularization in a future numerical study. In particular this allows us to explore the relative effects of the hard scattering time $x_0^+$, the degree of localization of the hard vertex $\sigma$, the virtuality $M^2$ and the saturation scale characterizing the medium, which causes a momentum broadening that affects the relation between the measured momenta $\bm{p}',\bm{k}'$ and the splitting momentum $\bm{k}$.

\paragraph{Conclusions}
We derived the modification of a virtual-quark $q\to qg$ splitting caused by a dense gluon shockwave, by constructing the virtual quark state in a physically transparent way with an absorption of a high energy photon. We use a light cone perturbation theory and shockwave scattering method borrowed from small-$x$ calculations.
This allows us to interpret and identify the different contributions, and cleanly separate the amplitude into vacuum-like and medium-induced emission parts, whose interference is a genuinely new effect of the virtuality.
We believe that this is essential in order to understand and quantify the medium modifications of jets in the earliest, glasma, stage of a heavy ion collision, where a short-lived extremely dense gluonic medium exists at a timescale that could have a significant overlap with the hard vacuum-like showering. A localization of the hard scattering with a Gaussian wave packet,  and  the availability of established methods of evaluating averages of Wilson line configurations in small-$x$ physics offers a way to quantify the interplay in practice.

\paragraph{Acknowledgements}
We thank C.A. Salgado for discussions.
T.L.  has been supported by the Research Council of Finland, the Centre of Excellence in Quark Matter (project 364191).
I.S. is supported by the Deutsche Forschungsgemeinschaft (DFG) under grant CRC-TR 211 “Strong-interaction matter under extreme conditions” project no. 315477589-TRR 211.

\bibliographystyle{JHEP-2modlong}

\bibliography{ref}

\appendix
\begin{widetext}
    \section{Supplemental Material: Light-cone time integrals}
We denote by $x^+$ the light-cone time of the partons moving along the $+z$ direction, and by $p^-=\bm{p}^2/2p^+$ their light-cone energy.
States evolve as $e^{-iHx^+}$, so a vertex at $x^+$ carries the phase $e^{i(E_{\rm out}-E_{\rm in})x^+}$.
The photon vertex at $x_1^+$ injects the energy $p_1^-+\ell^-=1/\tau_f$ and creates the parent quark $q$ with momentum $(\ell^+,\bm{0})$ and thus an on-shell light cone energy $q^-=0$.
The gluon emission at $x_2^+$ produces the final state with energy $p'^-+k'^-$, with again the energies calculated from the 3-momenta of the quark and gluon.
The shockwave acts instantaneously at $x^+=0$ and turns $q$ into $q'$.
The emission changes the energy by $p'^-+k'^--q'^-=\bm{k}^2/2y(1-y)\ell^+=\bm{k}^2/\kap^2\tau_f\equiv E_{\bm{k}}$, with $\bm{k}$ the relative transverse momentum of the pair.
The final $q+g$ state differs from the initial $q+\gamma^*$ state by $p'^-+k'^--(p_1^-+\ell^-)=E_{\bm{k}}-1/\tau_f=\omega_{\bm{k}}$.
With the photon vertex weighted by $g(x_1^+-x_0^+)$, the light-cone time dependence of the amplitude is
\begin{align}
    \int dx_2^+\int^{x_2^+}dx_1^+\, g(x_1^+-x_0^+)\,e^{-ix_1^+/\tau_f}\,e^{iE_{\bm{k}}x_2^+}
    =\int dx_2^+\int^{x_2^+}dx_1^+\, g(x_1^+-x_0^+)\,e^{i\omega_{\bm{k}}x_1^+}\,e^{iE_{\bm{k}}(x_2^+-x_1^+)}\;, \label{eq:timeint}
\end{align}
where the limit $x_1^+ < x_2^+$ leaves out initial state radiation. 
The three time orderings in the different diagrams  restrict the integration ranges  to $x_1^+<0<x_2^+$ for $\mathcal{A}_A$, $x_1^+<x_2^+<0$ for $\mathcal{A}_B$ and $0<x_1^+<x_2^+$ for $\mathcal{A}_C$.

We first integrate over the emission time $x_2^+$. The limit $x_2^+\to\infty$ is regularized by a damping factor $e^{-\varepsilon x_2^+}$, which we however can drop in the final expressions.
\begin{align}
    \mathcal{A}_A:\; & \int_0^\infty\!dx_2^+\,e^{iE_{\bm{k}}(x_2^+-x_1^+)} = \frac{i\,e^{-iE_{\bm{k}}x_1^+}}{E_{\bm{k}}  }\;,
    \nonumber\\
    \mathcal{A}_B:\; & \int_{x_1^+}^0\!dx_2^+\,e^{iE_{\bm{k}}(x_2^+-x_1^+)} = \frac{e^{-iE_{\bm{k}}x_1^+}-1}{iE_{\bm{k}}}\;,
    \nonumber\\
    \mathcal{A}_C:\; & \int_{x_1^+}^\infty\!dx_2^+\,e^{iE_{\bm{k}}(x_2^+-x_1^+)} = \frac{i}{E_{\bm{k}}}\;.
\end{align}
Since $\omega_{\bm{k}}-E_{\bm{k}}=-1/\tau_f$, the integrals over $x_1^+$ are
\begin{align}
    \mathcal{A}_A:\; & \frac{i}{E_{\bm{k}}}\int_{-\infty}^0\!dx_1^+\,g(x_1^+-x_0^+)\,e^{-ix_1^+/\tau_f}\;,
    \nonumber\\
    \mathcal{A}_B:\; & \frac{1}{iE_{\bm{k}}}\int_{-\infty}^0\!dx_1^+\,g(x_1^+-x_0^+)\,\big[e^{-ix_1^+/\tau_f}-e^{i\omega_{\bm{k}}x_1^+}\big]\;,
    \nonumber\\
    \mathcal{A}_C:\; & \frac{i}{E_{\bm{k}}}\int_0^\infty\!dx_1^+\,g(x_1^+-x_0^+)\,e^{i\omega_{\bm{k}}x_1^+}\;,
\end{align}
They are $i\tau_f$ times $G_{\rm before}$ and $G_{\rm after}$ of Eq.~(\ref{eq:Glt}) below, and the three orderings become
\begin{align}
    \mathcal{A}_A:\; -\frac{\tau_f}{E_{\bm{k}}}\,G_{\rm before}(-1/\tau_f)\;,
    \qquad
    \mathcal{A}_B:\; \frac{\tau_f}{E_{\bm{k}}}\big[G_{\rm before}(-1/\tau_f)-G_{\rm before}(\omega_{\bm{k}})\big]\;,
    \qquad
    \mathcal{A}_C:\; -\frac{\tau_f}{E_{\bm{k}}}\,G_{\rm after}(\omega_{\bm{k}})\;.
\end{align}
The common prefactor $\tau_f/E_{\bm{k}}=\kap^2\tau_f^2/\bm{k}^2$ is the energy denominator of $\phi_0$, which gives the wave function of Eq.~\eqref{eq:phi0} of the main text.

The integrals over $x_1^+$ are the Fourier transforms of the parts of $g$ before and after the shockwave,
\begin{align}
    G_{\rm before}(\omega) & = -\frac{i}{\tau_f}\int_{-\infty}^0 dx^+\,g(x^+-x_0^+)\,e^{i\omega x^+}\;,
    \nonumber\\
    G_{\rm after}(\omega) & = -\frac{i}{\tau_f}\int_0^{\infty} dx^+\,g(x^+-x_0^+)\,e^{i\omega x^+}\;.
    \label{eq:Glt}
\end{align}
Their sum is the Fourier transform of the whole envelope, $G_{\rm before}+G_{\rm after} = -(i/\tau_f)\sqrt{2\pi}\,\sigma\,e^{i\omega x_0^+-\omega^2\sigma^2/2}$.
For $\sigma\to\infty$ at fixed $x_0^+$, this Gaussian peak reduces to an energy-conservation delta function.
For $g=1$ one has, restoring the $i\varepsilon$'s to regularize the behavior at $x^+\to \pm \infty$, $G_{\rm before}(-1/\tau_f)=1$, $G_{\rm before}(\omega_{\bm{k}})=-\kap^2/(\bm{k}^2-\kap^2-i\varepsilon)$ and $G_{\rm after}(\omega_{\bm{k}})=\kap^2/(\bm{k}^2-\kap^2+i\varepsilon)$, the plane-wave wave functions that reproduce the  $\phi_\pm$ of the main text.

\paragraph{Hard vertex far from the shockwave.}
When the hard vertex is far from the shockwave, $|x_0^+|\gg\sigma$, the envelope lies entirely on one side of it.
The integral over the other side vanishes, and the integral over the side that contains the envelope can be extended to the whole axis.
The neglected parts are bounded by $\int_0^\infty dx^+\,g(x^+-x_0^+)$ for $x_0^+\ll-\sigma$, or by $\int_{-\infty}^0 dx^+\,g(x^+-x_0^+)$ for $x_0^+\gg\sigma$, which are of order $\sigma\,e^{-x_0^{+2}/2\sigma^2}$.
The remaining integral is a Gaussian integral over the whole axis, obtained by completing the square,
\begin{align}
    \int_{-\infty}^{\infty}dx_1^+\,e^{-(x_1^+-x_0^+)^2/2\sigma^2}\,e^{i\omega x_1^+}=\sqrt{2\pi}\,\sigma\,e^{i\omega x_0^+-\omega^2\sigma^2/2}\;.
    \label{eq:fullgauss}
\end{align}
For a hard vertex long before the shockwave, $x_0^+\ll-\sigma$, the integral $\int_0^\infty$ in $\mathcal{A}_C$ vanishes and $\int_{-\infty}^0$ in $\mathcal{A}_A$ and $\mathcal{A}_B$ becomes $\int_{-\infty}^{\infty}$.
With Eq.~(\ref{eq:fullgauss}) at $\omega=-1/\tau_f$ and $\omega=\omega_{\bm{k}}$, the integrals over $x_1^+$ give
\begin{align}
    x_0^+\ll-\sigma:\qquad
    \mathcal{A}_A:\; & \frac{i}{E_{\bm{k}}}\,\sqrt{2\pi}\,\sigma\,e^{-ix_0^+/\tau_f-\sigma^2/2\tau_f^2}\;,
    \nonumber\\
    \mathcal{A}_B:\; & \frac{1}{iE_{\bm{k}}}\,\sqrt{2\pi}\,\sigma\,\Big[e^{-ix_0^+/\tau_f-\sigma^2/2\tau_f^2}-e^{i\omega_{\bm{k}}x_0^+-\omega_{\bm{k}}^2\sigma^2/2}\Big]\;,
    \nonumber\\
    \mathcal{A}_C:\; & 0\;.
    \label{eq:before}
\end{align}
For a hard vertex long after the shockwave, $x_0^+\gg\sigma$, the integrals $\int_{-\infty}^0$ in $\mathcal{A}_A$ and $\mathcal{A}_B$ vanish and $\int_0^\infty$ in $\mathcal{A}_C$ becomes $\int_{-\infty}^{\infty}$,
\begin{align}
    x_0^+\gg\sigma:\qquad
    \mathcal{A}_A:\; & 0\;,
    \qquad
    \mathcal{A}_B:\; 0\;,
    \nonumber\\
    \mathcal{A}_C:\; & \frac{i}{E_{\bm{k}}}\,\sqrt{2\pi}\,\sigma\,e^{i\omega_{\bm{k}}x_0^+-\omega_{\bm{k}}^2\sigma^2/2}\;.
    \label{eq:after}
\end{align}
Dividing by the common factor $\tau_f/E_{\bm{k}}$ as above, the wave functions of Eq.~\eqref{eq:phiX} of the main text become
\begin{align}
    x_0^+\ll-\sigma:\qquad
    \phi_A & = \frac{i}{\tau_f}\,\sqrt{2\pi}\,\sigma\,e^{-ix_0^+/\tau_f-\sigma^2/2\tau_f^2}\,\phi_0\;,
    \nonumber\\
    \phi_B & = -\frac{i}{\tau_f}\,\sqrt{2\pi}\,\sigma\,\Big[e^{-ix_0^+/\tau_f-\sigma^2/2\tau_f^2}-e^{i\omega_{\bm{k}}x_0^+-\omega_{\bm{k}}^2\sigma^2/2}\Big]\,\phi_0\;,
    \qquad
    \phi_C=0\;,
    \nonumber\\
    x_0^+\gg\sigma:\qquad
    \phi_A & = \phi_B = 0\;,
    \qquad
    \phi_C=\frac{i}{\tau_f}\,\sqrt{2\pi}\,\sigma\,e^{i\omega_{\bm{k}}x_0^+-\omega_{\bm{k}}^2\sigma^2/2}\,\phi_0\;.
    \label{eq:phifar}
\end{align}
In both limits the sum of the three wave functions is $(i/\tau_f)\sqrt{2\pi}\,\sigma\,e^{i\omega_{\bm{k}}x_0^+-\omega_{\bm{k}}^2\sigma^2/2}\,\phi_0$, the vacuum wave function.
For $x_0^+\gg\sigma$ it comes entirely from $\phi_C$: the splitting takes place after the shockwave and is not affected by it.
For $x_0^+\ll-\sigma$ the factor $e^{-\sigma^2/2\tau_f^2}$ is the Fourier component of the envelope at the light-cone energy difference $-1/\tau_f$ between the emitting quark and the initial state, i.e.\ the amplitude for the parent quark to be still virtual when it reaches the shockwave.
It enters $\phi_A$ and, with the opposite sign, $\phi_B$, so that it cancels in the sum.
For $\sigma\gg\tau_f$ this factor is negligible, $\phi_A\to0$, and $\phi_B$ alone carries the vacuum wave function: the gluon emission is completed before the shockwave.

\end{widetext}

\end{document}